%% file: main.tex
\DocumentMetadata{lang=en-US,testphase={phase-III,math,table,title,firstaid}}
\documentclass[11pt,twoside]{article}
\makeatletter
\let\taggedstartsection\@startsection
\let\taggedsect\@sect
\let\taggedssect\@ssect
\let\taggedxsect\@xsect
\makeatother
\usepackage[utf8]{inputenc}
\usepackage{lea20250909}
\input{tagging-setup}
\usepackage{mathtools,booktabs,array,longtable,needspace,tikz,tabularx,xurl,placeins}
\DeclareUrlCommand\code{\urlstyle{tt}}
\hypersetup{pdftitle={Determination Patterns in Infinite Boolean Dependency Models},pdfauthor={Arthur Freitas Ramos; David Barros Hulak; Ruy Jose Guerra Barretto de Queiroz},pdfsubject={Determination patterns, source sharing, and source inference},pdfkeywords={determination, Boolean networks, structural equations, infinite regress, fixed points, Isabelle/HOL}}
\theoremstyle{leatheoremstyle}
\newtheorem{theorem}{Theorem}
\newtheorem{proposition}[theorem]{Proposition}
\newtheorem{lemma}[theorem]{Lemma}
\newtheorem{definition}[theorem]{Definition}
\newtheorem{corollary}[theorem]{Corollary}
\newcommand{\Pow}{\mathcal P}
\newcommand{\Acc}{\operatorname{Acc}}
\newcommand{\Reach}{\operatorname{Reach}}
\newcommand{\Anc}{\operatorname{Anc}}
\newcommand{\WF}{\mathsf{WF}}

\newcommand{\Class}{\mathcal M}
\usetikzlibrary{arrows.meta,positioning}
\title{Determination patterns in infinite Boolean dependency models}
\shorttitle{Determination in Boolean dependency models}
\author{\textsc{Arthur Freitas Ramos}\\\textsc{David Barros Hulak}\\\textsc{Ruy Jose Guerra Barretto de Queiroz}}
\date{}
\AtBeginBibliography{\raggedright}
\fancypagestyle{firstpage}{\fancyhf{}\fancyfoot[C]{\small\thepage}}
\begin{document}
\raggedbottom
\thispagestyle{firstpage}
\begingroup\tagpdfsetup{table/tagging=presentation}\maketitle\endgroup\thispagestyle{firstpage}
\begin{abstract}
Which combinations of determined and undetermined variables can a dependency graph support? For monotone Boolean mechanisms with prescribed root values and normalized nonroot functions, we characterize exactly which partitions into forced-on, forced-off, and ambiguous variables are realizable. The criterion combines internal paths from roots with an ambiguous-parent condition. It applies to arbitrary carriers and parent sets, and its witnesses can preserve every listed input's functional relevance. On finite graphs, feasibility and symbolic witness construction take linear time; individual attainability does not imply joint attainability. The family of attainable determinate regions is independent of the root context, although the realizing mechanisms may vary. Realization at each context separately differs from synthesis of one mechanism across all contexts. For an infinite chain in which each link depends on its successor and a source, one fully relevant mechanism gives a unique solution at every source context exactly when every tail contains two links sharing a source. The repeated source may differ between tails. A copy expansion shows how this criterion depends on the variable representation. Within this semantics, activity and determination across all unconditioned solutions entail active-root ancestry without requiring global well-foundedness. The result distinguishes local dependence, determination by a complete model, and source generation in causal-regress arguments. The characterization and synthesis results are mechanized in Isabelle/HOL, with a separate Lean companion.

\end{abstract}

\section{What does a dependency graph determine?}
A dependency graph may be part of an explanation without specifying how inputs are aggregated. A source and a further supporter might jointly suffice for an effect, or either might suffice alone. Even when the aggregation rules and source values are fixed, simultaneous solutions may disagree about the effect. Structural-equation accounts of grounding and infinite-variable causal modeling distinguish these ingredients \citep{Schaffer2016,PetersHalpern2025}. We ask which patterns of residual underdetermination a prescribed graph permits: can some variables be settled while specified others remain unsettled, and which settled values can occur together?

This is a specification problem before it is a claim about the actual world. A proposed explanation or positive rule system may require certain conclusions to be settled while leaving others open. Requirements that can be met separately may prove incompatible when combined. Our characterization tests the joint requirement and supplies a realizing mechanism when one exists. For a specified mechanism, agreement across solutions asks whether its equations and boundary data settle a target without further global selection. The question can be answered without requiring every variable to be settled.

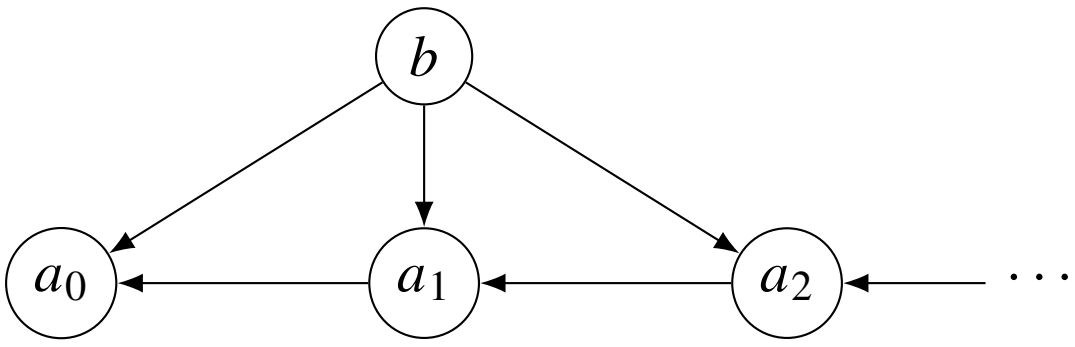
\begin{figure}[htbp]
\centering
\par\begingroup\tagpdfparaOff
\tagstructbegin{tag=Figure,alttext={An active root b supports each link a n of an infinite spine. Each link also has the next link as a parent. Arrows run from supporter to supported item. OR gives a unique solution at b equals one; AND admits two solutions.}}
\tagmcbegin{tag=Figure}\SuspendTagging{spine-diagram}
\begin{tikzpicture}[>=Latex, every node/.style={font=\normalsize},node distance=23mm]
\node[draw,circle,inner sep=3pt] (b) at (0,1.5) {$b$};
\node[draw,circle,inner sep=3pt] (a0) at (-2.4,0) {$a_0$};
\node[draw,circle,inner sep=3pt] (a1) at (0,0) {$a_1$};
\node[draw,circle,inner sep=3pt] (a2) at (2.4,0) {$a_2$};
\node (dots) at (4.1,0) {$\cdots$};
\draw[->] (b)--(a0); \draw[->] (b)--(a1); \draw[->] (b)--(a2);
\draw[->] (a1)--(a0); \draw[->] (a2)--(a1); \draw[->] (dots)--(a2);
\node[align=center] at (0,-.9) {$a_n=b\lor a_{n+1}\quad\text{or}\quad a_n=b\land a_{n+1}$};
\end{tikzpicture}
\par\ResumeTagging{spine-diagram}\tagmcend\tagstructend\endgroup
\caption{One graph, different determinacy. Arrows run from supporter to supported item. Every $a_n$ has parents $b$ and $a_{n+1}$; further source arrows follow the same pattern. With $b=1$, OR has one solution and AND has two. The root has infinitely many successors, but each nonroot has a finite parent set.}\label{fig:spine}
\end{figure}

We work with normalized monotone Boolean mechanisms. A variable is forced on if active in every solution, forced off if inactive in every solution, and ambiguous otherwise. Theorem~\ref{thm:patterns} characterizes exactly which three-way partitions are realizable on a fixed graph at a prescribed source context, even when every listed input must remain functionally relevant. On finite graphs, the criterion checks feasibility and constructs a symbolic fully relevant witness in linear time. In the finite specification audit in Section~\ref{sec:classification}, each of two variables can have any of the three statuses, but only four of their nine joint status patterns are attainable. In the infinite spine of Figure~\ref{fig:spine}, the criterion permits exactly an initial segment of determined links, or all of them. Corollary~\ref{cor:regions} shows that the entire family of attainable determinate regions is independent of the source context, although their values and realizing functions may change.

Infinity matters even without cycles. In a finite acyclic dependency graph, accessibility and root reachability both cover the carrier, so every admissible mechanism determines every variable. In an infinite acyclic graph, every variable may have a root ancestor while an infinite predecessor chain remains. Root reachability then permits determination but does not guarantee it for every mechanism, as Corollary~\ref{cor:targets} makes precise.

We also ask whether one mechanism can determine all variables at every source context. Without full relevance, root ancestry suffices. With relevance, source sharing matters: Theorem~\ref{thm:sharing} gives an exact criterion for infinite two-parent labelled spines. A copy expansion tests how that criterion depends on the variable signature and intervention repertoire. For causal-regress arguments, Proposition~\ref{prop:positive} shows that an active target determined across all unconditioned solutions has an active-root ancestor, even when other ancestors remain ambiguous. The philosophical issue is which explanatory commitments justify that determination premise or, alternatively, least-solution selection.

Section~\ref{sec:related} locates the realization problem in the literature. Sections~\ref{sec:representation}--\ref{sec:classification} give the semantics and complete characterization; Sections~\ref{sec:sem}--\ref{sec:payoff} develop uniform synthesis, source inference, and their scope. Section~\ref{sec:verification} and Appendix~\ref{app:verification} describe the formalizations.

\section{Related problems and the contribution}\label{sec:related}
Our main contribution is an exact criterion for joint determination specifications on a fixed graph. Theorem~\ref{thm:patterns} realizes prescribed least and greatest solutions, and Corollary~\ref{cor:regions} characterizes the resulting family of determinate regions. The labelled-spine synthesis criterion addresses the further requirement of one mechanism across contexts. The source inference is an application; the grounded-fixed-point characterization is a credited specialization.

\subsection{Structural equations and infinite models}
Schaffer's min/max and AND/OR examples separate a graph from its aggregation functions \citep[pp.~61--63, 79 n.~32]{Schaffer2016}. His well-foundedness restriction for infinite grounding models is motivated by inheritance of reality \citep[pp.~95--96]{Schaffer2016}. We ask which determinacy guarantee requires that restriction within a specified function class. \citet[pp.~1--2]{PetersHalpern2021} give the infinite copying equations $X_i=X_{i+1}$ and their two constant solutions. Generalized causal models describe outcomes under contexts and interventions \citep[sections~2--3]{PetersHalpern2025}, while their axiomatization distinguishes acyclicity from unique outcomes \citep[Definition~3.4 and Theorem~5.2]{HalpernPeters2022}. Our question concerns the extremal solutions attainable by completions of one possible-input graph.

\subsection{Boolean-network and ADF realization}
For finite monotone Boolean networks with an exact interaction graph, \citet{AracenaRichardSalinas2017} bound fixed-point counts and lattice structure. Their threshold and gated AND--OR constructions retain every edge's functional relevance \citep[Lemmas~6 and 9]{AracenaRichardSalinas2017}. \citet{AdigweEtAl2026} characterize models supporting prescribed equilibria on finite balanced networks and study multistability, including exact equilibrium counts. Their framework allows constants and redundant inputs \citep[Definitions~2.4--2.7, Remark~2.13 and section~2.4]{AdigweEtAl2026}. The subsequent finite signed-network analysis of \citet{HarshavardhanEtAl2026} characterizes models supporting prescribed equilibria and network structures supporting multistability among single-high states \citep[sections~3 and 6]{HarshavardhanEtAl2026}. Theorem~\ref{thm:patterns} instead prescribes the exact least/greatest pair, with nonroot normalization and optional full edge relevance, on arbitrary carriers. To realize that pair, one must exclude solutions below or above it as well as include the two proposed equilibria.

Boolean-network sketches synthesize finite networks from structural, functional, and dynamical constraints, including monotonicity and essential inputs \citep[section~3.1]{BenesEtAl2023}. We give an explicit graph-theoretic criterion for exact extremal-pair realization in a positive class, rather than a general inference framework.

Realizability is also studied in abstract dialectical frameworks (ADFs). \citet[Theorem~5]{Puhrer2015} shows that every individual three-valued interpretation on a finite vocabulary is realizable as a grounded interpretation when the ADF may be chosen; see also \citet{Puhrer2020}. Here the parent graph and source context are fixed, the nonroot functions are positive and normalized, and every listed edge can be required to remain relevant. Theorem~\ref{thm:patterns} characterizes the graph-relative obstructions created by these constraints. After the characterization, we give the finite correspondence between our three statuses and positive ADF grounded semantics, using the ADF/Boolean-network connection of \citet{HeyninckKnorrLeite2025}.

\subsection{Uniformity and source inference}
\citet[section~2.2]{PauleveRichard2010} study topological fixed points: assignments fixed by every network with a given signed interaction graph. Our notion of determination concerns agreement within one mechanism's solution set; different mechanisms may determine different values. \citet[section~2.2 and Corollary~2]{Richard2015} characterizes finite networks whose coordinate-fixed subnetworks all have unique fixed points. Our clamping result concerns an infinite labelled-spine family and accompanies a criterion for synthesizing one relevant mechanism across source contexts.

Least-model semantics and grounded fixed points supply the source-generation interpretation \citep{VanEmdenKowalski1976,BogaertsVennekensDenecker2015}; accessibility is a least universal-predecessor fixed point \citep{JeanninKozenSilva2017}. The foundation literature distinguishes root ancestry, full grounds, and termination \citep{RabinRabern2016,Dixon2016,Pearson2023}, starting from stopping problems \citep[sections~5--6, 8]{MelchiorForthcoming}, and transmission from source premises \citep{Trogdon2018}. Section~\ref{sec:cohoe} uses these distinctions to isolate the additional commitments needed for a source inference.

\section{Contexts, mechanisms, and determination}\label{sec:representation}
Let $C$ be an arbitrary carrier and $D\subseteq C\times C$, with $D(y,x)$ directed from supporter $y$ to supported item $x$. Put
\[
 P(x)=\{y\in C:D(y,x)\},\qquad B=\{x\in C:P(x)=\varnothing\}.
\]
The roots $B$ are exogenous in this representation. A context is any Boolean assignment $u:B\to\{0,1\}$; write $B_1=u^{-1}(1)$ and $B_0=u^{-1}(0)$. All such assignments are admitted; this specifies the context space without imposing probabilistic independence or metaphysical free recombination.

\begin{definition}[Admissible mechanism]\label{def:admissible}
For each nonroot $x\in C\setminus B$, a local mechanism $f_x:\Pow(P(x))\to\{0,1\}$ is monotone and normalized:
\[
 f_x(\varnothing)=0,\qquad f_x(P(x))=1.
\]
Write $\Class(C,D)$ for the class of these families. A family is \emph{fully edge-relevant} if every $y\in P(x)$ has some $S\subseteq P(x)\setminus\{y\}$ such that
\begin{equation}\label{eq:relevance}
 f_x(S)=0,\qquad f_x(S\cup\{y\})=1.
\end{equation}
\end{definition}
The intended setting is a specification in which listed inputs supply positive support: adding active support cannot defeat an output, no nonroot activates without any input, and the complete input suffices. These requirements give monotonicity and normalization, while leaving open the aggregation choice between joint sufficiency (AND), alternative sufficiency (OR), and other positive rules. The class suits positive acceptance conditions and restricted dependence explanations; systems with inhibition or intrinsic nonroot activation require a different class. A nonconstant monotone Boolean function is automatically normalized, so full relevance at a nonroot already entails normalization. Relevance is possible influence somewhere in the formal input space. It need not be influence at the actual context, or at configurations compatible with the other equations.

Given $f$ and $u$, define the contextual operator
\begin{equation}\label{eq:boundary}
 \Phi_{f,u}(X)=B_1\cup\{x\in C\setminus B:f_x(X\cap P(x))=1\}.
\end{equation}
A solution is $X\subseteq C$ with $X=\Phi_{f,u}(X)$; write $\mathsf{Sol}(f,u)$ for the solution set. Values indicate activity in a static model, not temporal stages. Changing $u$ retains every vertex, edge and nonroot equation; it neither deletes inactive roots nor replaces endogenous equations.

The operator is monotone on $\Pow(C)$. Its least and greatest fixed points, $\mu_{f,u}$ and $\nu_{f,u}$, exist, are themselves solutions, and bound every solution. Define
\begin{equation}\label{eq:K}
\begin{aligned}
 L(f,u)&=\mu_{f,u}, & Z(f,u)&=C\setminus\nu_{f,u},\\
 Q(f,u)&=\nu_{f,u}\setminus\mu_{f,u}, & K(f,u)&=L(f,u)\cup Z(f,u).
\end{aligned}
\end{equation}
These are, respectively, the forced-on, forced-off, ambiguous and determinate regions. All solutions agree on $T\subseteq C$ exactly when $T\subseteq K(f,u)$; the whole system is unique exactly when $K(f,u)=C$. A unique solution is necessarily least. Within this semantics, we call least-solution membership \emph{source generation}; the next theorem makes its rooted-path content precise.

For $S\subseteq C$, let $\Reach_S(T)$ consist of vertices reached by finite reflexive $D$-paths lying entirely in $S$ and starting in $T\cap S$. Put $R=\Reach_C(B)$. Let $W=\Acc(D)$ be the accessible part, equivalently the least fixed point of
\[
 A(X)=\{x\in C:P(x)\subseteq X\}.
\]
Write $\WF(C,D)$ for well-foundedness of the carrier-restricted relation; then $W=C$ iff $\WF(C,D)$. Accessibility can require transfinite stages. If all parent sets are finite, $\Phi_{f,u}$ preserves increasing countable unions and iteration from the empty set reaches its least fixed point by stage $\omega$. No finiteness assumption is imposed here.

At the all-active context $u=\mathbf{1}$, where $\mathbf{1}(b)=1$ for every root $b$, $C$ is fixed, so $\nu_{f,\mathbf{1}}=C$ and \NoMathInterwordSpace{$K(f,\mathbf{1})=\mu_{f,\mathbf{1}}$}. At other contexts, a unique solution can be empty. The region $K$ is not monotone in the pointwise order on mechanisms: on Figure~\ref{fig:spine} with $b=0$, AND is uniquely off while the larger OR mechanism becomes ambiguous copying. An operator sandwich alone does not classify determination.
\section{Exact realization of determination patterns}\label{sec:classification}
We ask which three-way partitions can be realized \emph{jointly}, rather than whether an individual vertex can be determinate. The criterion applies without finite-carrier or finite-parent assumptions.

\Needspace{10\baselineskip}
\begin{theorem}[Complete pattern realization]\label{thm:patterns}
Fix $C,D,u$ and a partition $C=L\mathbin{\dot\cup}Z\mathbin{\dot\cup}Q$. There exists an admissible fully edge-relevant mechanism with
\[
 \mu_{f,u}=L,\qquad \nu_{f,u}=C\setminus Z=L\cup Q
\]
if and only if
\begin{align}
 B_1\subseteq L,\quad B_0\subseteq Z, &\label{eq:root-status}\\
 \Reach_L(B_1)=L,\quad \Reach_Z(B_0)=Z, &\label{eq:internal-status}\\
 \forall x\in Q\quad P(x)\cap Q\ne\varnothing. &\label{eq:ambiguous-parent}
\end{align}
The same conditions characterize realization without the relevance requirement.
\end{theorem}
\begin{proof}
For necessity, every solution respects the source assignment. Suppose $L=\mu_{f,u}$ and let $H=\Reach_L(B_1)$. Since $H\subseteq L$ and $L$ is fixed, monotonicity gives $\Phi_{f,u}(H)\subseteq L$. If $x\in\Phi_{f,u}(H)\setminus B$, empty-input rejection gives a parent of $x$ in $H$. Appending its edge to an internal rooted path puts $x$ in $H$. Active roots are already in $H$. Thus $H$ is pre-fixed, so leastness gives $L\subseteq H$.

For the forced-off region $Z=C\setminus\nu_{f,u}$, put $J=\Reach_Z(B_0)$ and $Y=C\setminus J$. We have $\nu_{f,u}\subseteq Y$. Every member of $\nu_{f,u}$ therefore belongs to $\Phi_{f,u}(Y)$ by monotonicity. If $x\in Y\setminus\nu_{f,u}$, then $x\in Z\setminus J$. It is not a root, since every inactive root belongs to $Z$ and hence to $J$ by a zero-length path, while every active root belongs to $\nu_{f,u}$. Nor can it have a parent in $J$, as the corresponding path would reach $x$ inside $Z$. Hence all its parents lie in $Y$, and full-input acceptance puts it in $\Phi_{f,u}(Y)$. Thus $Y$ is post-fixed, so $Y\subseteq\nu_{f,u}$ and $Z=J$. Finally, if an ambiguous node had only determinate parents, the least and greatest solutions would agree on its entire input and hence on its output, a contradiction.

For sufficiency, use OR at every nonroot in $L$ and AND at every nonroot in $Z$. For $x\in Q$, partition its parents into
\[
 I_x=P(x)\cap Q,\qquad E_x^1=P(x)\cap L,\qquad E_x^0=P(x)\cap Z
\]
and define
\begin{equation}\label{eq:lower-witness}
 f_x(S)=[(S\cap I_x\ne\varnothing)\land(E_x^1\subseteq S)]
       \lor[S\cap E_x^0\ne\varnothing].
\end{equation}
Condition~\eqref{eq:ambiguous-parent} makes $I_x$ nonempty. This rule is monotone and normalized. Every parent is relevant: for an $I_x$ input use the other-input configuration $E_x^1$; for an $E_x^1$ input use one $I_x$ input and all remaining $E_x^1$ inputs, with $E_x^0$ off; for an $E_x^0$ input use the empty configuration. These witnesses work with infinite parent sets as well. OR and AND also retain relevance of every parent.

Every solution contains $L$, by propagation along its finite paths from active roots, and excludes $Z$, by propagation of zero along its finite paths from inactive roots. With these determined inputs fixed, the rules on $Q$ reduce to OR over $I_x$. Consequently both $L$ and $L\cup Q$ are solutions. For their $L$ and $Z$ coordinates, the internal paths provide respectively an active parent or an inactive parent at each nonroot; the root values are prescribed. They are therefore exactly the least and greatest solutions. The construction is fully relevant, while necessity did not use relevance.
\end{proof}

\paragraph{Finite checking and construction.}
On a finite graph represented by adjacency lists, a proposed partition can be checked in $O(|C|+|D|)$ time. First check the root values, then perform reachability searches from $B_1$ within $L$ and from $B_0$ within $Z$, and finally scan each ambiguous vertex's parents for a member of $Q$. If the conditions hold, the proof constructs a fully relevant witness in the same time: the OR and AND rules and formula~\eqref{eq:lower-witness} have total formula size $O(|C|+|D|)$. This represents the local rules symbolically; it does not enumerate their truth tables.

\paragraph{A witness with all three parent classes.}
Take roots $p,z$ with $u(p)=1$, $u(z)=0$, and $P(q)=\{p,z,r\}$, $P(r)=\{q\}$. For $L=\{p\}$, $Z=\{z\}$, $Q=\{q,r\}$, formula~\eqref{eq:lower-witness} gives
\[
 q=(r\land p)\lor z,\qquad r=q.
\]
The two solutions are $(p,z,q,r)=(1,0,0,0)$ and $(1,0,1,1)$. Every input is relevant: at $q$, toggle $r$ with $(p,z)=(1,0)$, $p$ with $(r,z)=(1,0)$, or $z$ with $(r,p)=(0,0)$. The sole input at $r$ is relevant because it copies $q$. Some witnesses change inputs away from the prescribed context, as Definition~\ref{def:admissible} permits.

The theorem classifies extrema and coordinatewise agreement, but not every possible solution set. Ambiguous variables, in particular, need not vary independently. The two extremal solutions witness each variable's ambiguity simultaneously, but arbitrary mixtures of their coordinates need not solve the equations.

\begin{corollary}[All attainable determinate regions]\label{cor:regions}
For every fixed $u$ and $K\subseteq C$, some admissible fully relevant mechanism has $K(f,u)=K$ if and only if
\begin{equation}\label{eq:region-criterion}
 B\subseteq K,\qquad \Reach_K(B)=K,\qquad A(K)\subseteq K.
\end{equation}
The criterion is unchanged without relevance. Thus the entire family of attainable determinate regions, not only its endpoints, is independent of the source context.
\end{corollary}
\begin{proof}
A realized pattern supplies internal rooted paths in $L$ and $Z$ and an outside parent for every member of $Q=C\setminus K$. Conversely, given~\eqref{eq:region-criterion}, set $L=\Reach_K(B_1)$ and $Z=K\setminus L$. Any rooted path inside $K$ ending in $Z$ must stay outside $L$; otherwise its suffix would put its endpoint in $L$. Its initial root is therefore inactive. This proves the required internal $Z$ paths. The last condition gives every outside vertex an outside parent. Apply Theorem~\ref{thm:patterns}.
\end{proof}
The realizing functions and the values fixed on $K$ may depend on $u$. Context independence of the attainable \emph{family} does not exchange $\forall u\,\exists f$ with $\exists f\,\forall u$.

\paragraph{Auditing a finite joint specification.}\label{ex:audit}
Consider a positive rule system with fixed source values $p=1$, $z=0$ and two unresolved acceptance conditions whose parent sets are
\[
 P(x)=\{p,y\},\qquad P(y)=\{x,z\}.
\]
A specification assigns each of $x,y$ a status: forced on ($1$), forced off ($0$), or ambiguous ($?$). Each status is individually attainable at either variable, but only four of the nine pairs are jointly attainable:
\begin{center}\small
\tagpdfsetup{table/header-rows={1}}
\begin{tabular}{@{}ccc@{}}\toprule
Status of $(x,y)$ & Equation for $x$ & Equation for $y$\\\midrule
$(1,1)$ & $x=p\lor y$ & $y=x\lor z$\\
$(0,0)$ & $x=p\land y$ & $y=x\land z$\\
$(1,0)$ & $x=p\lor y$ & $y=x\land z$\\
$(?,?)$ & $x=p\land y$ & $y=x\lor z$\\\bottomrule
\end{tabular}
\end{center}
The first three rows have unique solutions; the last reduces to $x=y$ and has precisely the two assignments $(0,0)$ and $(1,1)$. All listed inputs remain relevant.

Theorem~\ref{thm:patterns} also explains each rejection without enumerating mechanisms. If just one of $x,y$ were ambiguous, all its parents would be determinate, violating~\eqref{eq:ambiguous-parent}. For the remaining excluded pair $(0,1)$, the proposed forced-off set $\{z,x\}$ has no internal path from $z$ to $x$, and the proposed forced-on set $\{p,y\}$ has no internal path from $p$ to $y$. Even when both variables must be determinate, their values cannot be demanded in every combination. The endpoint bounds $W\subseteq K\subseteq R$ miss both obstructions: here $W=\{p,z\}$ and $R=C$.

The audit either supplies local positive rules meeting a joint specification or identifies a requirement that must change. Under the finite positive ADF correspondence below, it tests prescribed true, false, and unknown conclusions. These statuses concern all solutions, not just one observed assignment.

\paragraph{An infinite specification with a finite determined part.}
On the shared-source spine of Figure~\ref{fig:spine}, Corollary~\ref{cor:regions} gives exactly
\[
 K_m=\{b\}\cup\{a_n:n<m\}\quad(m\in\mathbb N),\qquad K=C.
\]
Every link has a direct rooted path, while $A(K)\subseteq K$ requires $a_{n+1}\in K$ to imply $a_n\in K$. Hence a request to determine $a_1$ but leave $a_0$ ambiguous is impossible, although $\{b,a_1\}$ satisfies the endpoint bounds $W=\{b\}\subseteq K\subseteq R=C$.

For a feasible request $K_m$ at $b=1$, choose OR at positions $n<m$ and AND at positions $n\geq m$. The prefix is forced on and the remaining tail copies forever. There are exactly two solutions, with the tail entirely off or entirely on. At $b=0$, reversing AND and OR forces the prefix off and leaves the same two tail choices. Every gate retains both inputs' relevance. The construction settles precisely the requested finite part without settling the infinite remainder. Reversing the gates changes the mechanism: the two witnesses illustrate context-by-context realization, not one mechanism succeeding at every context.

\begin{corollary}[Attained bounds and target criteria]\label{thm:main}\label{cor:targets}
Fix a root context $u$. For every admissible $f$,
\[
 W\subseteq K(f,u)\subseteq R.
\]
At this fixed context both endpoints are attained by fully relevant mechanisms. For $T\subseteq C$, agreement on $T$ is possible for some admissible mechanism iff $T\subseteq R$, and guaranteed for every admissible mechanism iff $T\subseteq W$. Both equivalences hold in the relevant subclass. In particular, at this $u$, some mechanism is uniquely solvable iff $R=C$, and every mechanism is uniquely solvable iff $\WF(C,D)$.
\end{corollary}
\begin{proof}
Every realized $K$ is rooted internally, so $K\subseteq R$; and $A(K)\subseteq K$ implies $W=\mu A\subseteq K$. Both $W$ and $R$ satisfy~\eqref{eq:region-criterion}: roots belong to them, their members have internal rooted paths, and they are closed under $A$. For $W$, well-founded induction gives the rooted paths; for $R$, any nonroot whose parents are all reachable is reachable. The remaining claims follow from endpoint attainment and $K=C$ iff uniqueness. Empty carriers and targets are included.
\end{proof}

The context $u$ was arbitrary, so the existential conclusion gives $\forall u\,\exists f$, not $\exists f\,\forall u$. The universal conclusion holds at each context and hence also gives $\forall u\,\forall f$. Uniform existence requires the separate analysis in Section~\ref{sec:sem}.

Here ``guaranteed for every mechanism'' means agreement within each mechanism's own solution set, not agreement between different mechanisms. Consider a three-vertex graph with two roots and their common target, with prescribed root values $1$ and $0$. Both AND and OR are normalized and fully relevant, and each gives a unique solution, but their target values are respectively $0$ and $1$.

\begin{proposition}[Target scope and single-parent collapse]\label{prop:single}
Let $T\subseteq C$ and $\Anc(T)=\{x\in C:\exists t\in T\ D^*(x,t)\}$. Fix a root context $u$. Every admissible mechanism determines $T$ if and only if the restriction of $D$ to $\Anc(T)$ is well founded. The same equivalence holds when the quantification is restricted to fully edge-relevant mechanisms. Agreement is always within each mechanism's own solution set.

If every node has at most one parent, nonroots necessarily copy their sole parent. Then $W=R$, and possible determination and determination guaranteed for every mechanism coincide at every context.
\end{proposition}
\begin{proof}
By Corollary~\ref{cor:targets}, the first condition is equivalent to $T\subseteq W$ in either mechanism class. The ancestor set is predecessor closed. If $T\subseteq W$, all its ancestors are accessible, so the restricted relation is well founded. Conversely, well-founded induction on the predecessor-closed ancestor set proves accessibility of each of its members in $C$.

For the second claim, normalization makes each singleton-parent function copying. Define the root-augmented existential-predecessor operator
\[
 E_B(X)=B\cup\{x\in C:P(x)\cap X\ne\varnothing\}.
\]
When every parent set has at most one member, $A(X)=E_B(X)$ for every $X\subseteq C$, including at roots. Since $W=\mu A$ and $R=\mu E_B$, they coincide, and so do the target criteria.
\end{proof}

\paragraph{Positive ADF semantics.}
For finite carriers, the contextual model can be read as a positive ADF: root acceptance conditions are the constants prescribed by $u$, and nonroot conditions represent the $f_x$ \citep{Puhrer2015,HeyninckKnorrLeite2025}. Encode a three-valued interpretation by $[A,H]$, with $A\subseteq H\subseteq C$: its true, false, and unknown sets are $A$, $C\setminus H$, and $H\setminus A$. Its total completions are the $X$ with $A\subseteq X\subseteq H$. Monotonicity, with both endpoints among those completions, makes the consensus operator
\[
 \Gamma([A,H])=[\Phi_{f,u}(A),\Phi_{f,u}(H)].
\]
Information increases by enlarging $A$ and shrinking $H$. The least fixed point in this order is $[\mu_{f,u},\nu_{f,u}]$: this interval is fixed, and every fixed interval satisfies $\mu_{f,u}\subseteq A\subseteq H\subseteq\nu_{f,u}$. The three statuses therefore coincide with the true, false, and unknown parts of the ADF grounded interpretation. The four rows of the finite audit give exactly the attainable grounded status pairs on its fixed graph and source context, with every listed link relevant. The three-valued grounded interpretation must be distinguished from the grounded \emph{two-valued fixed point} considered in Section~\ref{sec:grounded}, which is $\mu_{f,u}$. For the rootless copying cycle $a=b$, $b=a$, the former leaves both variables unknown, whereas the latter is the all-off assignment.

\section{One mechanism for every source context}\label{sec:sem}
\subsection{Unrestricted synthesis and the role of relevance}
Corollary~\ref{cor:regions} allows its witness to depend on the root assignment. Thus $R=C$ characterizes $\forall u\,\exists f$ unique solvability. The synthesis question changes when a single mechanism must be chosen before the context.
\begin{theorem}[Context-uniform synthesis without full relevance]\label{thm:copy-synthesis}
For arbitrary $C,D$, some admissible mechanism is uniquely solvable at every root assignment if and only if $R=C$.
\end{theorem}
\begin{proof}
Necessity follows by specializing to any fixed context. For sufficiency, assign each vertex its shortest finite distance from a root. At each nonroot choose a parent with strictly smaller distance and let the node copy that parent. This is normalized and monotone, although other listed inputs may become irrelevant. The chosen-parent relation is well founded because distance decreases along it, and its roots are exactly the original roots. At every assignment to those roots, well-founded induction gives uniqueness; monotonicity supplies existence. Simultaneous selection of parents on an arbitrary carrier uses classical choice.
\end{proof}
Requiring every edge to be relevant leaves the fixed-context criteria unchanged, but can change context-uniform synthesis. For source-labelled spines, we can state an exact criterion.

\subsection{Source-labelled spines}
Let $B$ be a set of source vertices, disjoint from links $a_n$ for $n\in\mathbb N$, and let $\ell:\mathbb N\to B$. Define
\[
 P(b)=\varnothing\quad(b\in B),\qquad
 P(a_n)=\{\ell(n),a_{n+1}\}.
\]
Unused sources are allowed. As in Section~\ref{sec:representation}, all Boolean source assignments are admitted; restricting them can change the synthesis criterion. Every link has distance one from a root and every nonroot has two parents. The possible-input graph is acyclic and not well founded. A normalized monotone Boolean function of two inputs has four possibilities: AND, OR, or one of the two projections. Relevance of both inputs excludes the projections. Thus a relevant mechanism is specified by choosing AND or OR at each link, once and for all.

Write $g(n)=1$ for OR and $g(n)=0$ for AND. At a context $u$, link $n$ is \emph{forced} when $u(\ell(n))=g(n)$: OR is forced on by an active source and AND is forced off by an inactive source. Otherwise its equation reduces to copying $a_{n+1}$. Define
\[
 F(g,u)=\{n:u(\ell(n))=g(n)\}.
\]
A set of positions is cofinal when it meets every tail of $\mathbb N$.

\begin{lemma}[Forcing criterion]\label{lem:forcing}
For a fixed gate family and context, the spine has a unique solution exactly when $F(g,u)$ is cofinal. For a fixed $g$, uniqueness at every source context is equivalent to
\[
 \forall N\ \exists i,j\ge N:\quad
 \ell(i)=\ell(j)\ \text{and}\ g(i)\ne g(j).
\]
\end{lemma}
\begin{proof}
If forcing is cofinal, compare two solutions at any link $n$. Some forced position $m\ge n$ has the same value in both, and the fixed equations propagate this agreement backwards through the finite interval to $n$. Existence follows from monotonicity. If forcing ceases after $N$, the tail copies forever and admits both constant assignments, each extendible through the finite earlier prefix. Hence uniqueness fails.

Opposite gates at two occurrences of the same source cannot both copy under any assignment to that source. Such pairs in every tail therefore guarantee cofinal forcing in every context. Conversely, if a tail contains no same-source opposite-gate pair, assign each source occurring in that tail its copying value. The absence of an opposite pair makes this assignment consistent across repeated occurrences. Extend it arbitrarily to other sources. Then no position in that tail is forced.
\end{proof}

\begin{theorem}[Exact relevant source-sharing criterion]\label{thm:sharing}
A source-labelled spine admits one fully edge-relevant mechanism uniquely solvable at every root context if and only if
\begin{equation}\label{eq:source-sharing}
 \forall N\ \exists i,j\ge N:\quad i\ne j\ \text{and}\ \ell(i)=\ell(j).
\end{equation}
Equivalently, its source-label sequence is not eventually injective.
\end{theorem}
\begin{proof}
Necessity follows from Lemma~\ref{lem:forcing}. For sufficiency, color each occurrence of a source by the parity of the number of earlier occurrences of that same source, using the two colors for AND and OR. In any tail containing a repeated source, choose two consecutive occurrences of that source within the tail. Their finite occurrence counts differ by one, so they receive opposite gates. Lemma~\ref{lem:forcing} applies. This canonical coloring avoids an infinite choice of disjoint pairs and works for arbitrary source identities.
\end{proof}
The quantifiers in~\eqref{eq:source-sharing} do not require one source to recur infinitely often. The repeated source may be different in each tail. For example:
\begin{center}
\small
\setlength{\tabcolsep}{3pt}\tagpdfsetup{table/header-rows={1}}
\begin{tabular}{@{}>{\raggedright\arraybackslash}p{.28\linewidth}>{\raggedright\arraybackslash}p{.13\linewidth}>{\raggedright\arraybackslash}p{.53\linewidth}@{}}\toprule
Source pattern & Uniform? & Explanation \\\midrule
One source at every link & Yes & Alternate AND and OR; the two source values force complementary parities.\\
A fresh source for each consecutive pair & Yes & Give the two occurrences opposite gates. No source needs infinitely many occurrences.\\
A fresh source at every link & No & Whatever fixed gates are chosen, independent source values can make every equation copy.\\\bottomrule
\end{tabular}
\end{center}
Root reachability is total in all three graphs, so every individual context admits a successful relevant mechanism. In the last graph, no single relevant mechanism succeeds in every context. Without relevance, copying the source parent at each link succeeds throughout, at the cost of making the successor input irrelevant. Table~\ref{tab:quantifiers} summarizes the quantifier orders and their criteria. The unrestricted uniform result applies to arbitrary graphs; the relevance-sensitive middle criterion is specific to labelled spines.
\begin{table}[htbp]\centering\small\setlength{\tabcolsep}{3pt}
\tagpdfsetup{table/header-rows={1}}
\begin{tabular}{@{}>{\raggedright\arraybackslash}p{.24\linewidth}>{\raggedright\arraybackslash}p{.38\linewidth}>{\raggedright\arraybackslash}p{.32\linewidth}@{}}\toprule
Requirement & Mechanism class and scope & Exact criterion\\\midrule
$\forall u\,\exists f$ & Arbitrary graphs; with or without full edge relevance & $R=C$\\
$\exists f\,\forall u$ & Arbitrary graphs; relevance not required & $R=C$\\
$\exists f\,\forall u$ & Fully relevant labelled spines & Labels not eventually injective\\
$\forall f\,\forall u$ & Arbitrary graphs; either mechanism class & $\WF(C,D)$\\\bottomrule
\end{tabular}
\caption{Three quantifier orders for unique solvability. Each requirement concerns the solutions of the mechanism and context currently quantified over.}\label{tab:quantifiers}
\end{table}

The full context space is essential. Restrict the fresh-source spine to the two contexts in which all sources have the same value. Alternating AND and OR then gives cofinal forcing: $0$ forces every AND position and $1$ every OR position. Lemma~\ref{lem:forcing} gives uniqueness despite the injective labels. In this example, restricting source variation can replace label repetition.

The graphs above are global possible-input graphs. Once a source context is fixed, a forced link no longer depends on its successor. Cofinal forcing therefore makes the context-specific sensitive endogenous graph well founded, even though the global graph is not. Source sharing ensures that every context breaks the successor chain somewhere in every tail, while the global possible-input graph remains non-well-founded.

\paragraph{Interventions on the labelled spine.}
The forcing argument also applies to this family under hard interventions defined as follows. For any set $I\subseteq\mathbb N$ and prescribed Boolean values $w_n$, replace precisely the equations at links in $I$ by $a_n=w_n$, leaving the roots and other equations unchanged. If the original gate family is unique at every source context, every such intervened system is also unique at every source context. Indeed, its forced positions include $I\cup(F(g,u)\setminus I)$, which is cofinal whenever $F(g,u)$ is; the fixed/copying argument proves existence and uniqueness. The result permits infinite $I$ and is specific to this spine family and replacement semantics.

\subsection{A representation test: copying a source}\label{sec:representation-test}
The source-sharing criterion fixes both the variable signature and the full space of root contexts. Changing the representation can alter the relevance-sensitive synthesis problem while preserving selected observable behavior. Start with fresh sources $b_n$ and the unrestricted projection model $a_n=b_n$, where the listed successor input is ignored. Add distinct copy variables and equations
\begin{equation}\label{eq:majority-copy}
 c_n=b_n,\qquad
 a_n=\operatorname{maj}(b_n,c_n,a_{n+1}),
\end{equation}
where $\operatorname{maj}(r,s,t)=(r\land s)\lor(r\land t)\lor(s\land t)$.

\begin{proposition}[Relevant copy expansion]\label{prop:copy-expansion}
The expanded mechanism is normalized, monotone and fully relevant at every listed input. At every source context it has the unique solution $c_n=a_n=u(b_n)$. More generally, after replacing any set $I$ of original link equations by prescribed values $a_n=w_n$, its solutions project exactly onto the corresponding intervened projection model:
\[
 c_n=u(b_n),\qquad
 a_n=\begin{cases}w_n&n\in I,\\u(b_n)&n\notin I.\end{cases}
\]
This preservation does not extend to arbitrary interventions on the added copies.
\end{proposition}
\begin{proof}
Each majority input is relevant by setting the other two to opposite values. The copy equations force $c_n=b_n$, and $\operatorname{maj}(r,r,t)=r$, independently of $t$. This proves the exact solutions, including arbitrary original-link clamps. For failure with added-copy interventions, set all roots to zero and replace \emph{every} copy equation by $c_n=1$. Then the links satisfy $a_n=a_{n+1}$ and have two constant solutions. The intervention here clamps infinitely many copies.
\end{proof}

The successor input is relevant only when $b_n\ne c_n$, a configuration excluded by the unmodified copy equations. It remains sensitive even with the root context fixed if other endogenous inputs may be varied independently; compatibility with the entire equation system is a further restriction. Full functional relevance is therefore a property of a chosen variable representation and input space. The example tests the fixed-signature assumption behind Theorem~\ref{thm:sharing}: preservation of the specified observable behavior does not ensure preservation of relevance-sensitive synthesis criteria. The preservation claim concerns the specified projection model, whose successor input was irrelevant, rather than an arbitrary fully relevant binary-spine mechanism.

\citet[Definition~4.2 and Lemma~4.3]{Halpern2016Models} studies conservative extensions through preservation of old-variable interventional formulas in finite recursive models. \citet[Definitions~3.13--3.14]{BeckersHalpern2019} distinguish abstraction notions partly by the interventions they require to be preserved. In our infinite example, the intervention repertoire is explicit: original-link interventions are preserved, unrestricted interventions on new variables are not. What is preserved is interventional solvability, not actual-causation judgments.

\subsection{Observations are not source assignments}
An endogenous observation restricts solutions without changing their equations or root values. For positive observations $O$, the conditioned solutions are
\[
 \mathsf{Sol}(f,u\mid O)=\{X\in\mathsf{Sol}(f,u):O\subseteq X\}.
\]
The rootless copying equations $a_n=a_{n+1}$ have exactly the all-off and all-on solutions \citep[pp.~1--2]{PetersHalpern2021}. Observing $a_0=1$ leaves only the all-on solution but introduces no root and does not make the unconditioned equations unique. Conversely, at a source context where conjunction forces all links off, observing a link on leaves no solution. Neither filtering is the contextual synthesis question, and neither is an intervention replacing an equation.
\section{Determination and a positive source inference}\label{sec:cohoe}
Local functional determinism does not guarantee a unique simultaneous solution. A unique unconditioned solution is nevertheless least, and activity together with unconditioned target determination suffices for a source inference.

\begin{proposition}[Active determinate targets]\label{prop:positive}
For every solution $X\in\mathsf{Sol}(f,u)$,
\[
 X\cap K(f,u)=\mu_{f,u}.
\]
Consequently, if $a\in X$ and all unconditioned solutions agree on $a$, then $a$ has a finite path from an active root lying entirely in the forced-on region. If the whole solution is unique, it equals $\mu_{f,u}=\nu_{f,u}$.
\end{proposition}
\begin{proof}
Every solution contains $\mu_{f,u}$ and is contained in $\nu_{f,u}$. Thus it contains the forced-on part of $K$ and none of its forced-off part. The internal active-root path follows from the necessity direction of Theorem~\ref{thm:patterns}.
\end{proof}
The premise concerns the selected target. It does not require the whole actual assignment to be least or its possible-input graph to be well founded. A dependent active target has a distinct root ancestor; reflexive ancestry at a root is not immediate self-causation. An empty target yields no existence claim, and a determined zero alone yields root ancestry but not an active source. The path is a necessary rooted-ancestry witness for active determination; it need not, by itself, provide all the sufficient support required by a conjunctive mechanism.

\paragraph{Example: a determined target with ambiguous ancestors.}\label{ex:target}
Let $C=\{b,t\}\mathbin{\dot\cup}\{c_n:n\in\mathbb N\}$, with all displayed vertices distinct, root context $u(b)=1$, and equations
\[
 t=b\lor c_0,\qquad c_n=c_{n+1}\quad(n\in\mathbb N).
\]
The copying chain is either all off or all on. The active root forces $t$ on in either case, so the two solutions are $\{b,t\}$ and $C$. Hence
\[
 \mu_{f,u}=\{b,t\},\qquad \nu_{f,u}=C,\qquad K(f,u)=\{b,t\}.
\]
Every $c_n$ belongs to the target's ancestor cone, since it has a finite path to $t$. That cone contains the rootless infinite copying chain and is not well founded. If the all-on solution is actual, these ancestors are active but lie outside the least solution. Even so, $b\to t$ is an internally forced-on root path. Target determination therefore permits nonleast activity within the target's own dependency component.

Every listed input remains formally relevant. The $c_0$ input can affect the OR output when $b=0$, although the context $b=1$ makes it insensitive. The example concerns possible-input ancestry, not an infinite chain of actual sensitive influence on $t$. Replacing OR by AND makes $t$ copy $c_0$ at the same context and become ambiguous. Thus determination by the selected mechanism is weaker than the mechanism-universal guarantee of Proposition~\ref{prop:single}.

\begin{center}\small\setlength{\tabcolsep}{3pt}
\tagpdfsetup{table/header-rows={1}}
\begin{tabular}{@{}>{\raggedright\arraybackslash}p{.50\linewidth}>{\raggedright\arraybackslash}p{.44\linewidth}@{}}\toprule
Premise & Source inference within this semantics\\\midrule
Local input sensitivity or indispensability & Insufficient.\\
Activity in an arbitrary solution & Insufficient.\\
Uniqueness after observational filtering & Insufficient.\\
Activity plus agreement across all unconditioned solutions & Active-root ancestry, through forced-on nodes.\\
A unique unconditioned solution & The entire solution is least.\\\bottomrule
\end{tabular}
\end{center}
Rootless copying and its positive-observation filter witness the first three failures; Proposition~\ref{prop:positive} establishes the last two implications.

\subsection{Grounded generation}\label{sec:grounded}
The global commitment of least-solution selection can also be stated as a groundedness condition. For a fixed point $X=\Phi_{f,u}(X)$, consider
\begin{equation}\label{eq:grounded}
 \forall\varnothing\ne S\subseteq X\qquad
 S\cap\Phi_{f,u}(X\setminus S)\ne\varnothing.
\end{equation}
Every nonempty active portion must contain an active boundary source or a member sufficiently supported without activity from that portion. Roots satisfy the condition through their prescribed boundary values, not through an additional parent. Evaluating the unchanged operator on $X\setminus S$ is not an intervention replacing those equations.

\begin{proposition}[Grounded fixed-point specialization]\label{prop:grounded}
For an admissible $f$, any context $u$ and a fixed point $X$ of $\Phi_{f,u}$, condition~\eqref{eq:grounded} holds iff $X=\mu_{f,u}$.
\end{proposition}
For monotone operators, this is the grounded-fixed-point characterization of \citet[author manuscript, Proposition~3.10 and the discussion preceding Proposition~3.5]{BogaertsVennekensDenecker2015}, specialized to the contextual operator.
\begin{proof}
For any monotone set operator $F$ and fixed $X$, if $X=\mu F$ and the condition fails at $S$, then $F(X\setminus S)\subseteq X\setminus S$; this contradicts leastness. Conversely, if $X\ne\mu F$, take $S=X\setminus\mu F$. It is nonempty and $F(X\setminus S)=\mu F$ cannot meet it. Apply this to $\Phi_{f,u}$.
\end{proof}
Condition~\eqref{eq:grounded} must quantify over infinite portions. In the all-on rootless copying chain, every nonempty finite portion passes the removal test: its highest-indexed member has a successor outside that portion. The entire active chain fails the test. In the all-on rooted AND spine, the set of all links likewise fails it, whereas in the source-on OR spine the condition holds despite the infinite predecessor chain. Root ancestry, local necessity, and grounded generation are therefore distinct. Global unconditioned uniqueness entails groundedness; active target determination entails only that target's least-solution membership.

\subsection{The Cohoe--Oberle application}
Cohoe argues that an essentially ordered series exercises its causal power derivatively and therefore requires a nonderivative source; his objection concerns this dependence rather than infinite cardinality alone \citep[accepted manuscript, sections~C--E]{Cohoe2013}. Oberle questions the passage from absence of nonderivative power to absence of derivative efficacy. A series without a source differs from a source-backed series considered after its source is removed \citep[section~3, ``Caleb Cohoe'']{Oberle2022}. Conditional on the chosen carrier, possible-input relation, admitted contexts and normalized monotone mechanism class, local borrowing alone admits source-free activity, while two stronger premises support source inferences.

Suppose local borrowing is represented by satisfaction of normalized monotone equations, with each listed input relevant or even indispensable. Rootless copying, $a_n=a_{n+1}$, satisfies these requirements and admits the all-on assignment. Local borrowing, so interpreted, therefore fails to entail an active-root ancestor for an active target. Whether it adequately represents wholly derivative efficacy remains a separate question. On a single-parent chain, copying is the only admissible mechanism, so strengthening aggregation within this class cannot eliminate the example.

The target-determination premise requires the equations and root context to determine the active target's value across all their solutions. This premise differs from the claim that the actual target has a definite value. Every Boolean assignment already gives each variable one value, including the rootless all-on assignment. Unconditioned determination additionally requires agreement with every assignment satisfying the same equations and boundary values. Together with activity it entails a finite forced-on path from an active root, by Proposition~\ref{prop:positive}. The example above shows that neither uniqueness of the whole solution nor leastness of all actually active ancestors is required.

The positive motivation is that the offered explanatory information should be sufficient. Hold fixed the equations and boundary data said to settle whether the target is active. If two compatible assignments disagree on that target, those data leave its activity open; selecting one assignment would add information absent from the account. Requiring agreement closes this gap while allowing disagreement elsewhere, as the determined-target example shows. The demand is local to the explanandum, even though it tests whole-model solutions. It neither assumes global well-foundedness nor rules out every infinite dependence chain.

This requirement is appropriate when the account is offered as sufficient to settle the target, rather than only to describe its possible dependence patterns. It need not apply to every useful causal model or metaphysical explanation. An opponent can regard alternative solutions as distinct possible situations, accept incomplete explanatory information, or add a selection principle. In the last case the principle is part of the proposed explanation and must be justified independently. The theorem identifies the source consequence of settlement by the unconditioned equations; it does not derive the demand for settlement from derivative efficacy. Observing the target to be active cannot supply the missing justification: conditioning selects the all-on rootless copying solution just as effectively.

The global-groundedness premise requires the entire actual assignment to satisfy condition~\eqref{eq:grounded}. By Proposition~\ref{prop:grounded}, this amounts to selecting the least solution. It excludes internally sustained all-on copying and constrains every actual component, whereas target determination concerns a specified active target.

Target determination and global groundedness impose different commitments and justify different conclusions. Neither follows from a locally consistent observed assignment. Their source conclusions remain carrier-relative and imply neither a unique universal source nor divine attributes. Source deprivation is a distinct experiment: setting the shared root off leaves the AND spine uniquely off but turns the OR spine into ambiguous copying, retaining its vertices and edges. Whether derivative power warrants either premise is a substantive metaphysical question.

\section{Consequences and scope}\label{sec:payoff}
The main result lets a fixed dependency graph constrain joint explanatory specifications. The finite audit separates individually possible statuses from jointly feasible ones; the spine audit constructs an exactly determined finite part of an otherwise ambiguous infinite model. Internal rooted paths and the ambiguous-parent condition supply the missing constraints beyond accessibility and root reachability. They also give explicit relevant witnesses, not only a feasibility verdict.

Context independence of the attainable family does not provide one mechanism for all contexts. The labelled-spine criterion identifies precisely how source sharing can meet that stronger requirement with relevance. The copy expansion shows why the answer depends on the chosen variables and intervention repertoire. It also cautions against taking formal input relevance to be actual influence.

For Schaffer's infinite grounding models, determination at the actual context, determination by one mechanism across contexts, and determination across all admitted mechanisms must be distinguished. Well-foundedness is exactly necessary for the last guarantee in this class, not for determination by a particular mechanism at a particular context. His inheritance-of-reality motivation may demand more than solvability. For causal-regress reconstruction, the positive target inference isolates a sufficient semantic premise weaker than leastness of the whole actual assignment; the groundedness condition states that stronger premise precisely.

The carrier and relation must represent the intended dependence, and a root in one model need not be independent outside it \citep{Ioannou2025}. Boolean values abstract from qualitative powers and from the distinction between possession and exercise. Monotonicity excludes inhibition, and normalization excludes intrinsic nonroot activation. Every Boolean root assignment is admitted, so restricting contexts can change the synthesis criterion. Our general graphs allow loops, while the graphs of our direct infinite structural equation models are irreflexive. The results do not define actual causation or establish that formal source generation represents genuine derivative efficacy.

\FloatBarrier
\section{Formalization}\label{sec:verification}
The characterization, synthesis, representation, and source-inference results are formalized in Isabelle/HOL \citep{VerifiedSource2026}, with a separate Lean development of corresponding results \citep{LeanCompanion2026}. Appendix~\ref{app:verification} specifies the source snapshots, encoding correspondence, theorem declarations, and build commands. The finite ADF correspondence, linear-time checking observation, and worked examples are proved directly in the text. Appendix~\ref{app:reconstruction} relates the mechanism semantics to the relational foundation framework used by the Isabelle development.

\Needspace{4\baselineskip}

\section*{Acknowledgements}
AI tools assisted with the formalizations and manuscript editing.

\appendix
\section{Relational foundation principles}\label{app:reconstruction}
The relational framework of \citet{AFP2026} distinguishes binary ancestry from plural support. Its Cohoe-style reconstruction combines caused existence, essential ordering, and a full-foundation premise. Transferring plural support to a binary relation requires each relevant $D$-edge to occur in a nonempty support whose members are $D$-ancestors. These translation assumptions differ from normalization and monotonicity: a least fixed point of the mechanism operator is not, by definition, a plural full ground.

The reconstruction associated with \citet{RomeroPerez2012} combines well-foundedness, caused existence, carrier coverage, and predecessor coverage to obtain both an independent root and a first cause for every caused item. Predecessor coverage is needed for this combined conclusion, not for bare root existence on a nonempty well-founded carrier. Independence of those premises is relative to that conclusion. The Isabelle encoding of well-foundedness is higher-order. The mechanism semantics developed here adds local functions and source contexts to the relational framework and asks which determination guarantees follow.

\input{verification-appendix}

\printbibliography
\end{document}

%% file: tagging-setup.tex
\makeatletter
\let\@startsection\taggedstartsection
\let\@sect\taggedsect
\let\@ssect\taggedssect
\let\@xsect\taggedxsect
\renewcommand\section{\@startsection{section}{1}{\z@}{-3.5ex \@plus -1ex \@minus -.2ex}{2.3ex \@plus .2ex}{\normalfont\normalsize\bfseries}}
\renewcommand\subsection{\@startsection{subsection}{2}{\z@}{-3.25ex\@plus -1ex \@minus -.2ex}{1.5ex \@plus .2ex}{\normalfont\normalsize\itshape}}
\renewcommand\@seccntformat[1]{\textup{\csname the#1\endcsname.}\quad}
\makeatother
\tagpdfsetup{math/alt/use=true}
\ExplSyntaxOn
\bool_gset_false:N\g__tag_float_sect_bool
\NewDocumentCommand{\NoMathInterwordSpace}{m}
  {\tag_spacechar_off: #1 \tag_spacechar_on:}
\ExplSyntaxOff

%% file: verification-appendix.tex
\section{Formalization and reproduction}\label{app:verification}
\subsection{Isabelle source, encoding, and reproduction}
The Isabelle/HOL development uses Isabelle2025-2 and nine extension sessions over \emph{Foundations and Limits of Essentially Ordered Causal Regress Arguments} \citep{AFP2026}. The BSD-licensed source \citep{VerifiedSource2026}, including its dependencies, theorem inventory, checksums, and build script, is available at
\begin{quote}\footnotesize
\href{https://github.com/Arthur742Ramos/causal-efficacy-isabelle/tree/544f9084c00f4373581d230610e471fe445579e5}{\code{Arthur742Ramos/causal-efficacy-isabelle}}\\
commit \code{544f9084c00f4373581d230610e471fe445579e5}.
\end{quote}
At nonroots, the paper uses local functions on parent-input subsets. The HOL encoding extends them to total set predicates by $f'_x(S)=f_x(S\cap P(x))$. This extension preserves normalization, monotonicity, relevance, and the contextual operator. Canonical entries at roots are ignored by that operator, which inserts the prescribed active-root set $B_1$. General results allow arbitrary carriers and parent sets; spine examples use countable link carriers disjoint from their sources and copies.

From the pinned Isabelle source root, run
\begin{quote}\footnotesize\ttfamily
ISABELLE=/path/to/Isabelle2025-2/bin/isabelle\\
export ISABELLE\\
bash build.sh
\end{quote}
The script builds the pattern, source-sharing, and copy-majority sessions and their dependencies. The option \code{document_variants=} disables document generation, not proof checking.

\Needspace{7\baselineskip}
\subsection{Theorem correspondence}\label{app:verified}
The table maps the numbered results to Isabelle declarations. Pattern witnesses are explicit OR/AND/gated-OR formulas; unrestricted uniform synthesis uses classical parent choice; relevant spine synthesis uses occurrence parity.
\begin{center}
\footnotesize
\setlength{\tabcolsep}{3pt}
\renewcommand{\arraystretch}{1.06}
\tagpdfsetup{table/header-rows={1}}
\begin{tabular}{@{}>{\raggedright\arraybackslash}p{.25\linewidth}>{\raggedright\arraybackslash}p{.71\linewidth}@{}}
\toprule
Paper statement & Isabelle declaration\\\midrule
Theorem~\ref{thm:patterns} & \code{exact_relevant_pattern_realization}; necessity does not require relevance.\\
Shared-source initial segments & \code{shared_spine_attainable_initial_segments}.\\
Corollary~\ref{cor:regions} & \code{exact_relevant_region_realization}, \code{attainable_regions_context_independent}.\\
Corollary~\ref{cor:targets} & \code{contextual_determination_interval}, relevant endpoint and target equivalences.\\
Proposition~\ref{prop:single} & \code{target_accessibility_iff_ancestral_well_founded}, \code{single_parent_foundation_iff_well_founded}, combined with contextual bounds.\\
Theorem~\ref{thm:copy-synthesis} & \code{some_mechanism_every_context_unique_iff_local_foundation}.\\
Lemma~\ref{lem:forcing}, Theorem~\ref{thm:sharing} & \code{unique_solution_iff_cofinal_forcing}, \code{relevant_labelled_spine_synthesis_iff}.\\
Spine link-clamping consequence & \code{relevant_synthesis_survives_all_hard_interventions}.\\
Proposition~\ref{prop:copy-expansion} & \code{copy_majority_all_contexts}, \code{carrier_expanded_solution_bridge}, \code{original_link_interventions_unique}, \code{copy_interventions_nonunique}.\\
Proposition~\ref{prop:positive} & \code{active_determinate_is_least}, \code{active_determinate_internal_root_path}, \code{unique_unconditioned_solution_is_least}.\\
Proposition~\ref{prop:grounded} & \code{contextual_grounded_fixed_iff_least}, using \code{grounded_fixed_iff_least}.\\
\bottomrule
\end{tabular}
\end{center}
The formalization covers the listed declarations. The ADF correspondence, finite checking complexity, and worked examples are derived directly in the text.

\paragraph{Finite checks.}\label{app:reproduction}
The accompanying finite tests enumerate all 531 labelled directed graphs on 0--3 vertices, including loops, and all normalized monotone local truth tables. They check 758 graph/context pairs, 42,943 profile/context cases, and 19,918 three-status partitions. Exactly 1,116 patterns are realized, each with a tested fully relevant witness. Fixedness is tested on every Boolean assignment, independently of extremal iteration; relevance is tested on all parent inputs. The tests also check the region criterion on all 4,165 graph/subset pairs. They supplement the arbitrary-carrier proofs.

\subsection{Lean companion}\label{app:lean}
The separate Lean development \citep{LeanCompanion2026} uses Lean~4.35.0-rc2 and the following source snapshot:
\begin{quote}\footnotesize
\href{https://github.com/Arthur742Ramos/Math-Formalization/tree/72f60228093835438744c37babc68d80e330f755/causal-efficacy/determination-patterns}{\code{Arthur742Ramos/Math-Formalization}}\\
commit \code{72f60228093835438744c37babc68d80e330f755}\\
subproject \code{causal-efficacy/determination-patterns}.
\end{quote}
Run \texttt{lake\ build} in that subproject with its pinned toolchain to build the default \code{DeterminationPatterns} library and its imports. Its source map identifies counterpart declarations in the \code{DeterminationPatterns} namespace, but records comparisons with an earlier 16-page manuscript. A dated coverage note in the source package maps the present numbered results to declarations at the same immutable snapshot. The note reports source-level correspondence, not a new kernel build or completion of the release-wide checks left open in the snapshot's README. The two developments have separate definitions and proof objects; their correspondence is mathematical, not cross-kernel verification. Both permit empty carriers.

Two versioned Palomar records concern selected components. \citet{PalomarPattern2026} selects \code{exact_pattern_from_components}, corresponding to Theorem~\ref{thm:patterns}. \citet{PalomarUniform2026} selects the reachability bridge, forest-copy witness, and unrestricted synthesis equivalence of Theorem~\ref{thm:copy-synthesis}. The labelled-spine and copy-expansion results belong to the companion development, outside the scope of those selected checks.